\documentclass[
prx,
twocolumn,
amsmath,
amssymb,
amsfonts,
superscriptaddress,
eqsecnum,
nofootinbib,
10pt,
aps]{revtex4-2}

\usepackage{graphicx,xcolor,mathtools,bm,braket,newtxtext,newtxmath}
\usepackage[dvipsnames]{xcolor}
\usepackage[hyphenbreaks]{breakurl}
\usepackage[colorlinks=true,linkcolor=blue,citecolor=blue,urlcolor=blue]{hyperref}
\usepackage[normalem]{ulem}
\usepackage{float}
\usepackage{comment}

\usepackage[scaled=0.85]{helvet}   

\usepackage{siunitx}
\usepackage{physics}

\newcommand{\equalmark}{\textsuperscript{\(\bigstar\)}}

\begingroup

\footnotetext{These authors contributed equally.}
\endgroup

\begin{document}

\title{Experimental Demonstration of Long-Distance Air-to-Ground Photon-Ion Interaction}

\author{Sheng-Hsuan Huang\equalmark}
\affiliation{Department of Physics, Friedrich-Alexander-Universit\"at Erlangen-N\"{u}rnberg, 91058 Erlangen,  Germany}
\affiliation{Max-Planck-Institut f\"{u}r die Physik des Lichts, 91058~Erlangen, Germany}
\author{Hans Dang\equalmark}
\affiliation{Department of Physics, Friedrich-Alexander-Universit\"at Erlangen-N\"{u}rnberg, 91058 Erlangen,  Germany}
\affiliation{Max-Planck-Institut f\"{u}r die Physik des Lichts, 91058~Erlangen, Germany}
\author{Sebastian Luff\equalmark}
\affiliation{Department of Physics, Friedrich-Alexander-Universit\"at Erlangen-N\"{u}rnberg, 91058 Erlangen,  Germany}
\affiliation{Max-Planck-Institut f\"{u}r die Physik des Lichts, 91058~Erlangen, Germany}
\author{Thomas Dirmeier\equalmark}
\email[Contact author (WGMR Source): ]{thomas.dirmeier@mpl.mpg.de}
\affiliation{Department of Physics, Friedrich-Alexander-Universit\"at Erlangen-N\"{u}rnberg, 91058 Erlangen,  Germany}
\affiliation{Max-Planck-Institut f\"{u}r die Physik des Lichts, 91058~Erlangen, Germany}
\author{Martin Fischer\equalmark}
\email[Contact author (Ion Trap): ]{martin.fischer@mpl.mpg.de}
\affiliation{Max-Planck-Institut f\"{u}r die Physik des Lichts, 91058~Erlangen, Germany}
\author{Carlo Riester}
\affiliation{German Aerospace Center DLR, Institute of Communications and Navigation, 82234, Wessling, Germany}
\author{Till Dolejsky}
\affiliation{German Aerospace Center DLR, Institute of Communications and Navigation, 82234, Wessling, Germany}
\author{Markus Rothe}
\affiliation{Fraunhofer Institute for Applied Optics and Precision Engineering, IOF, 07745 Jena, Germany}
\author{Ingo Gebhart}
\affiliation{Fraunhofer Institute for Applied Optics and Precision Engineering, IOF, 07745 Jena, Germany}
\author{Peter Krause}
\affiliation{Fraunhofer Institute for Applied Optics and Precision Engineering, IOF, 07745 Jena, Germany}
\author{Yannick H\"offner}
\affiliation{Fraunhofer Institute for Applied Optics and Precision Engineering, IOF, 07745 Jena, Germany}
\affiliation{Faculty of Mathematics and Computer Science, Inselplatz 5, 07743 Jena, Germany}
\author{Conor Waldron}
\affiliation{Fraunhofer Institute for Applied Optics and Precision Engineering, IOF, 07745 Jena, Germany}
\author{Lea Bohne}
\affiliation{Fraunhofer Institute for Applied Optics and Precision Engineering, IOF, 07745 Jena, Germany}
\affiliation{Th\"{u}ringer Landessternwarte Tautenburg, 07778 Tautenburg, Germany}
\author{Martin Landmann}
\affiliation{Fraunhofer Institute for Applied Optics and Precision Engineering, IOF, 07745 Jena, Germany}
\author{Matthias Goy}
\affiliation{Fraunhofer Institute for Applied Optics and Precision Engineering, IOF, 07745 Jena, Germany}
\author{Gregor Sauer}
\affiliation{Fraunhofer Institute for Applied Optics and Precision Engineering, IOF, 07745 Jena, Germany}
\author{Nayana Jalimarad Shankarappa }
\affiliation{Fraunhofer Institute for Applied Optics and Precision Engineering, IOF, 07745 Jena, Germany}
\author{Tushar Parab}
\affiliation{Fraunhofer Institute for Applied Optics and Precision Engineering, IOF, 07745 Jena, Germany}
\author{Fabian Steinlechner}
\affiliation{Fraunhofer Institute for Applied Optics and Precision Engineering, IOF, 07745 Jena, Germany}
\author{Markus Sondermann}
\affiliation{Department of Physics, Friedrich-Alexander-Universit\"at Erlangen-N\"{u}rnberg, 91058 Erlangen,  Germany}
\affiliation{Max-Planck-Institut f\"{u}r die Physik des Lichts, 91058~Erlangen, Germany}
\author{Florian Moll}
\affiliation{German Aerospace Center DLR, Institute of Communications and Navigation, 82234, Wessling, Germany}
\author{Gerd Leuchs}
\affiliation{Department of Physics, Friedrich-Alexander-Universit\"at Erlangen-N\"{u}rnberg, 91058 Erlangen,  Germany}
\affiliation{Max-Planck-Institut f\"{u}r die Physik des Lichts, 91058~Erlangen, Germany}
\author{Christoph Marquardt}
\email[Contact author: ]{christoph.marquardt@fau.de}
\affiliation{Department of Physics, Friedrich-Alexander-Universit\"at Erlangen-N\"{u}rnberg, 91058 Erlangen,  Germany}
\affiliation{Max-Planck-Institut f\"{u}r die Physik des Lichts, 91058~Erlangen, Germany}

\date{\today}

\begin{abstract}
The realization of long-distance quantum networks poses one of the main challenges in establishing a global quantum internet. In recent years, there has been a focus on using satellites or other high-altitude platforms and free-space optical links to overcome distance limitations due to absorption in fiber networks. Yet, extending those connections beyond optical point-to-point links by introducing quantum memories/repeaters poses additional challenges, as the sources of quantum states have to be tuned and stabilized to narrow linewidth transitions while still complying with size and power constraints. The memory furthermore needs to be optimized for photon interaction efficiency. In this work, we demonstrate the successful coupling of light from a narrow-band downconversion source on board a research aircraft to a single trapped ion via an optical free-space link with a total link loss of approximately 55~dB.
\end{abstract}
\maketitle

\section{Introduction}
The practical realization of long-distance quantum communication networks is one of the key challenges to establishing a global quantum internet \cite{Kimble2008,Wehner18}. Such a network not only facilitates secure communication between distant parties \cite{Sasaki2011, Peev2009, Goy2025}, but may also serve as a tool for other tasks in quantum computing \cite{Main2025,Broadbent2009} or quantum metrology, e.g., using distant telescopes to create large effective apertures \cite{PhysRevLett.109.070503}.

In recent years, there has been a focus on the realization of long-distance quantum communication using satellites and optical free-space channels \cite{Belenchia2022} since the optical losses scale more favorably for long-distance free-space links compared to fiber links. Ground-breaking results have been achieved by the MICIUS mission that demonstrated the successful quantum key exchange as well as the distribution of quantum entanglement for the first time over intercontinental distances~\cite{PhysRevLett.120.030501, MICIUSentanglement}. Ever since, there has been a growing interest in bringing quantum communication systems into space and to explore the challenges connected to this \cite{Gunthner2017}, most notably the restrictive size, weight, and power constraints, as well as other challenges including fluctuating and fading channels or the influence of stray light during daytime operation. The experimental demonstrations thereby involve a number of different platforms in order to examine different aspects. These range from using aircraft and drones as terrestrial testbeds~\cite{PhysRevLett.126.020503,PhysRevLett.133.200801,conrad2025dronevehiclebasedquantumkey, Nauerth2013,Pugh_2017} over micro-  and CubeSat missions serving as fast and inexpensive testbeds for actual space performance of quantum communication hardware~\cite{Villar:20, Knips:22, Li2025, Hutterer2022, Petermann2025}, to full-size satellite missions demonstrating various aspects of quantum key distribution~\cite{ Gunthner2024, PhysRevLett.120.030501}, and other missions bringing quantum physics experiments into space~\cite{BECCAL, MAIUS}.

So far, both the satellites and ground stations 
do not employ quantum memories or repeaters as part of their node in a quantum network. However, the integration of quantum repeaters in long-distance free-space networks has been intensively studied~\cite{Liorni_2021, Guendogan2021}. Currently, the most promising candidates for the realization of such repeater and memory systems are based on atomic systems, either trapped~\cite{olmschenk2009,saha2025} or as part of an atomic gas~\cite{Sangouard2011} or other, solid-state based, platforms~\cite{Tittel_2025, Atature2018}. In order to realize efficient coupling of light to these systems, it is a hard requirement to match the parameters of the light field to the optical transitions of the memory system with precisely defined transition frequencies and optical bandwidths in the range of several \SI{10}{MHz}. For quantum states beyond coherent states of light, this requirement of spectroscopic precision already poses a challenge within the laboratory frame and much more so within the confines of mobile platforms. Particularly at high altitudes or in space, pressure variations lead to drastic changes in the performance and frequencies of measurement equipment and optical frequency references, e.g., vapor cells or calibration lasers~\cite{Bloom:66}. 

\begin{figure*}[hbtp!]
    \centering
    \includegraphics[width=.95\textwidth]{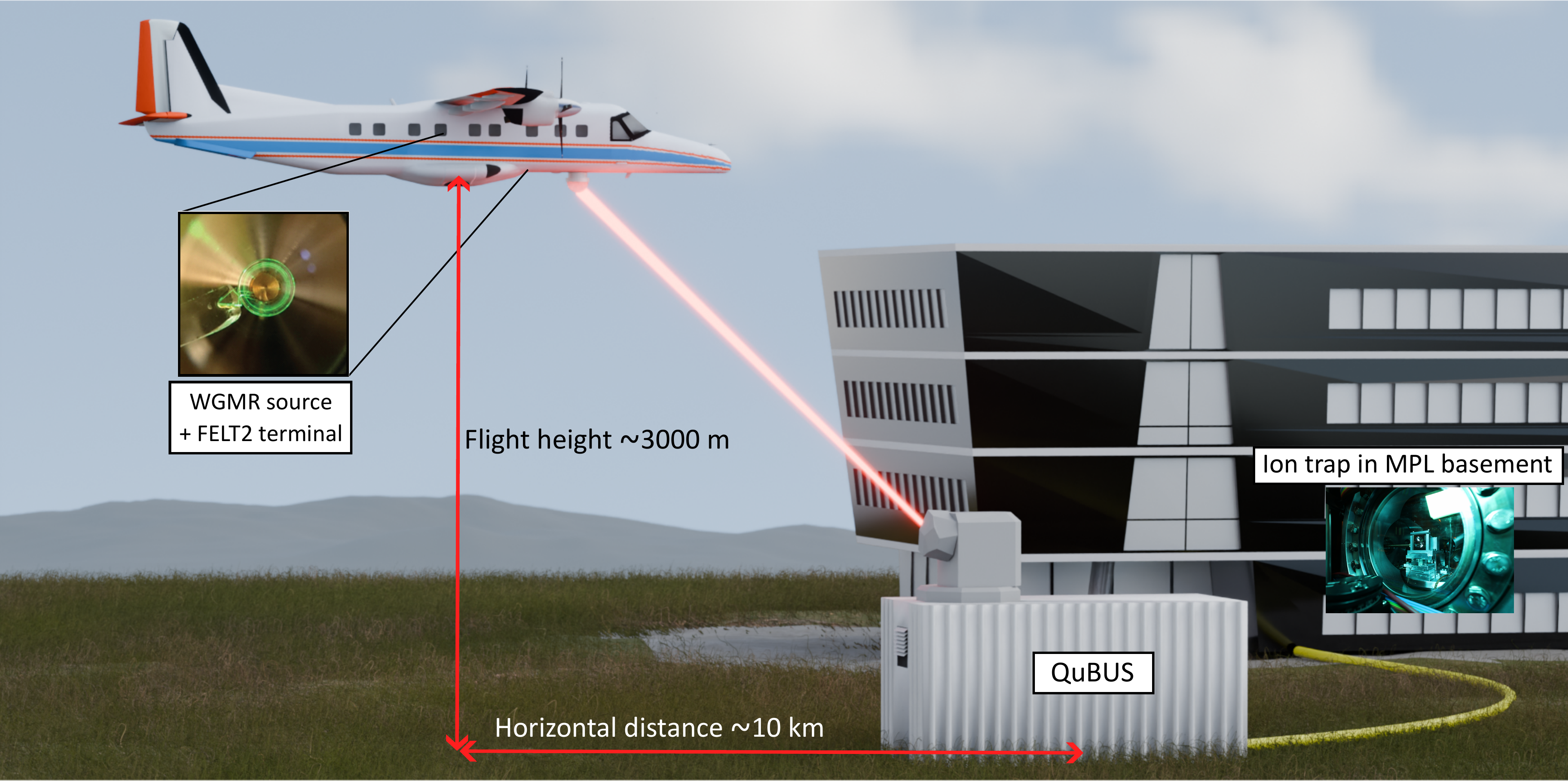}
    \caption{Schematic depiction of the experimental situation. A compact WGMR source is located on a DLR research aircraft together with the Free-Space Experimental Laser Terminal (FELT2) which guides the emitted light from the aircraft towards the mobile ground station (QuBUS). Inside the QuBUS, the light received from the aircraft is coupled into a polarization maintaining fiber and sent to the ion trap located within the MPL laboratories to interact with a trapped \(^{174}\)Yb\(^+\) ion. (Figure adapted from ‘Dornier Do 228’ (https://skfb.ly/MsOz) by helijah, licensed under Creative Commons Attribution 4.0. Changes were made.)}
    \label{fig:FigOne}
\end{figure*}

Additionally, efficient free-space quantum communication requires the control of parameters altered by the optical channel. These include wavefront distortions, polarization changes, and Doppler shifts. Adaptive optics (AO) systems are capable of correcting wavefront distortions in the transmitted light, enabling efficient coupling into single-mode or polarization-maintaining fibers. However, they do not correct polarization changes. Polarization de-rotation systems are required to compensate for polarization drifts induced by the optical channel, ensuring stable coupling to the final stage of information processing --- either detection or interaction with a quantum memory or repeater. Furthermore, Doppler shifts caused by large relative motions, or in extreme cases by changes in gravitational potential, must be compensated. 
These shifts are detrimental to optical communication and manifest in two ways: as a modulation of the pulse position inside a pulse train, requiring sophisticated interferometric methods for compensation~\cite{Hacker_2023} and as a frequency detuning that shifts the signal away from the target system's resonance, necessitating active compensation~\cite{DLR_Doppler}.

Lastly, the light must be interfaced with the memory. There are two possible ways to approach this requirement. One way is to interfere the light from the source with light emitted by the quantum memory on a beam splitter and generate entanglement upon detection of a coincidence between the two output ports. This requires a high collection efficiency of the light emitted by the memory in order to reduce losses, as well as, high temporal control of the photon arrival times. Lens-based imaging systems are typically limited to collection efficiencies of a few percent. Cavity~\cite{muecke2013, sterk2012} or waveguide~\cite{staunstrup2024} assisted systems improve the amount of collected photons but add additional complexity that can lead to a large amount of distinguishability of different nodes in the network. Another approach is to maximize the probability for the memory to absorb the incoming light field. To achieve this, the field needs to be tailored to the emission pattern of the memory~\cite{leuchs2012}. This has previously been shown using an ion trapped at the focus of a deep parabolic mirror~\cite{Fischer2014-cd, alber2017}.  

In this article, we demonstrate, to our knowledge for the first time, the successful interaction between a single photon capable narrow-bandwidth source on board a moving sender and a single trapped ion as the stationary receiver via an optical free-space link. To achieve efficient coupling of a light field to a single atom, the field must be tailored to the atom's transition in all degrees of freedom --- frequency, bandwidth, polarization, and spatial mode. An efficient setup therefore requires precise control over all these parameters. This becomes especially challenging in dynamic scenarios involving relative motion between sender and receiver, long-distance free-space transmission, and environmental fluctuations such as pressure changes, varying background light, and high optical losses. As a proof of principle, the source was operated in the optical parametric oscillator (OPO) regime—a non-trivial achievement for a single-photon source—demonstrating its capability to  interact with the desired transition. As shown in Fig.~\ref{fig:FigOne}, aboard a Dornier 228 operated by the flight experiment section of the German Aerospace Center (DLR), a whispering gallery mode resonator (WGMR) based source was integrated and produced the photons used for the photon-ion interaction. These were guided to the Free-Space Experimental Laser Terminal (FELT2) to be transmitted to a mobile optical ground station (QuBUS) developed by Fraunhofer IOF. An additional laser source was located on board for testing and calibration purposes. The light was transmitted via an onboard optical terminal to the ground station where it was coupled to an optical fiber and guided to an ion trap to interact with a trapped ion. In the following section, we describe the WGMR-based source, the hardware used to transmit and receive the light via the atmospheric channel, and the ion trap setup used to efficiently couple the light to the trapped ion.

This article is thereby structured as follows. We first describe the elements of the experimental setup consisting of a WGMR source located on the aircraft, the optical aircraft terminal and ground station, and the ion trap setup. We then explain the preparation and calibration steps preceding the photon-ion interaction and the procedure used to read out successful interaction events from the ion trap. Lastly, we will discuss the experimental results gathered during the measurement flights and draw our conclusions.
    

\section{Experimental Setup}

\subsection{WGMR Source}
\begin{figure}
    \centering
    \includegraphics[width=.95\columnwidth]{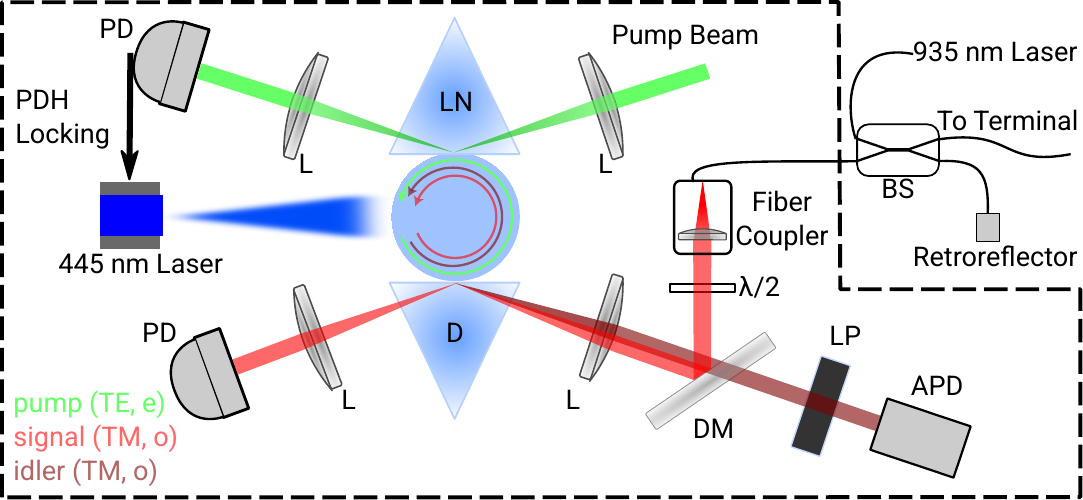}
    \caption{Sketch of the WGMR source setup. The beam path of the pump is marked in green, that of the signal in red, and the idler in maroon. The elements inside the dashed box are mounted on a $30\,\mathrm{cm}\times30\,\mathrm{cm}$ breadboard with mechanical vibration isolators. \textsf{BS}: fiber-based beamsplitter, \textsf{L}: lens, \textsf{LN}: x-cut lithium niobate prism, \textsf{PD}: photodetector, \textsf{D}: diamond prism, \textsf{DM}: dichroic mirror, \(\uplambda/\texttt{2}\): half waveplate, \textsf{LP}: long pass filter, \textsf{APD}: single photon detector. \textsf{TM}: transverse magnetic modes, \textsf{TE}: transverse electric field modes, \textsf{o}: ordinary, \textsf{e}: extraordinary.}
    \label{fig:WGMR_setup}
\end{figure}

The setup of the WGMR source is shown in Fig.~\ref{fig:WGMR_setup}. The WGMR used in this experiment is made from z-cut lithium niobate doped with 5\,\% MgO. It has the same shape as reported in Ref.~\cite{breunig2013whispering}. A 1047\,nm continuous-wave laser, combined with a second-harmonic generation (SHG) crystal, is used as pump laser. In this experiment, we primarily operate our source in the OPO regime in order to achieve the photon-ion interaction under extreme conditions. Notably, the source can also generate heralded single photons when pumped below the OPO threshold~\cite{Schunk15interfacing}. The wavelength of the signal beam is tuned to 935\,nm in order to interact with the \(^{2}\mathrm{D}_{3/2} \leftrightarrow {}^{3}\mathrm{D}\!\left[3/2\right]_{1/2}\) transition of the \(^{174}\)Yb\(^+\) ion~\cite{bell1991}. Based on energy conversion, the wavelength of the idler is then 1187\,nm. The pump beam is coupled into the WGMR via an x-cut lithium niobate prism. This prism is specifically chosen to couple the pump beam into the WGMR while highly suppressing the signal and idler beams that leak out of it~\cite{sedlmeir2017polarization}. The signal and idler beams are coupled out via a diamond prism located opposite of the in-coupling prism. The signal beam is then guided through an optical fiber to the FELT2 and sent to the QuBUS ground station. The WGMR is coarsely temperature stabilized using a Peltier element and a temperature controller. Additionally, a laser at 445\,nm shines onto the WGMR, serving as a heating laser to further stabilize the WGMR temperature~\cite{shafiee2020nonlinear}. The error signal is obtained from the reflected pump beam via the Pound–Drever–Hall~(PDH) method~\cite{Drever1983}. An additional 935\,nm laser serves as a `frequency standard' on board to ensure that the signal beam is at the correct frequency. A detailed explanation is provided in Sec.\ref{sec:methods_Interaction_Prep}. 

To interact efficiently with the ion, both the wavelength and bandwidth of the signal are important. The wavelength of the signal is determined by operating the source in the OPO regime and measuring the light directly using a wavelength meter. The wavelength is first coarsely tuned to 935\,nm by adjusting the temperature of the WGMR. Fine tuning is achieved by exerting additional mechanical stress on the WGMR via a top-mounted metal pin~\cite{huang2026}. See Appendix \ref{appendix:wgmr_freq_tuning} for details. The frequency uncertainty of the OPO signal is estimated from the beat signal between the OPO signal beam and a stable reference laser. See Appendix \ref{appendix:wgmr_freq_stability} for details. The frequency instability of the OPO signal beam extracted from the measurement is \({9.22\pm0.13}\)\,MHz.

In order to meet the space constraints on board, the optical setup was mounted on a $30\,\mathrm{cm}\times30\,\mathrm{cm}$ breadboard with mechanical vibration isolators to reduce vibrations caused by the plane. Details on the performance of the WGMR during the flight can be found in Appendix \ref{appendix:wgmr_performance}. The setup and the associated equipment were installed in two 19-inch racks. These racks were then mounted aboard the aircraft, allowing the operator to make on-the-fly adjustments.

\subsection{Atmospheric Link}

Optical signals from aircraft to ground are transmitted through the FELT2 terminal ~\cite{Nauerth2013}. The aircraft terminal optics is designed for bidirectional laser communication and features a two-stage pointing system supporting multiple wavelengths. Its telescope, with an aperture diameter of 30\,mm, is mounted in a motorized Coarse Pointing Assembly (CPA) attached to the aircraft fuselage. This allows the entire hemisphere below the aircraft to be viewed. An optical bench is mounted inside the aircraft cabin, where a Fine Steering Mirror (FSM) guides the beam from the optical bench in the aircraft cabin to the CPA. Precise pointing is realized by tracking on a beacon signal sent from the ground station.  

On the ground, the QuBUS ground station was used to receive the light from the aircraft~\cite{QubusSPIE2026}. It uses a 
roof mounted CPA 
to steer the light 
to a obscuration free telescope, with a receiving aperture of 200\,mm, onto an optical table within the ground station container. There, an AO unit consisting of a FSM and a deformable mirror are used to correct for the pointing and wavefront distortions incurred in the fluctuating free-space channel. After separation of the different quantum channel wavelengths and active polarization de-rotation, the \SI{935}{nm} light of the WGMR is coupled into a polarization maintaining fiber (length 150\,m) and guided to the ion trap laboratory located in the basement of the Max Planck Institute for the Science of Light (MPL). 

Tracking of the aircraft and ground station was achieved using two bidirectional tracking beams: one transmitted from the aircraft to the ground station, and the other from the ground station to the aircraft. Upon reception of both signals, an automated tracking protocol was activated to ensure that the FELT2 terminal on the aircraft remained aligned with the QuBUS ground station, and vice versa. During overflights, link losses were mitigated manually by the operators through real-time adjustments.



\subsection{Ion Trap Setup}
\label{sec:ion_trap}
\begin{figure}
    \centering
    \includegraphics[width=.95\columnwidth]{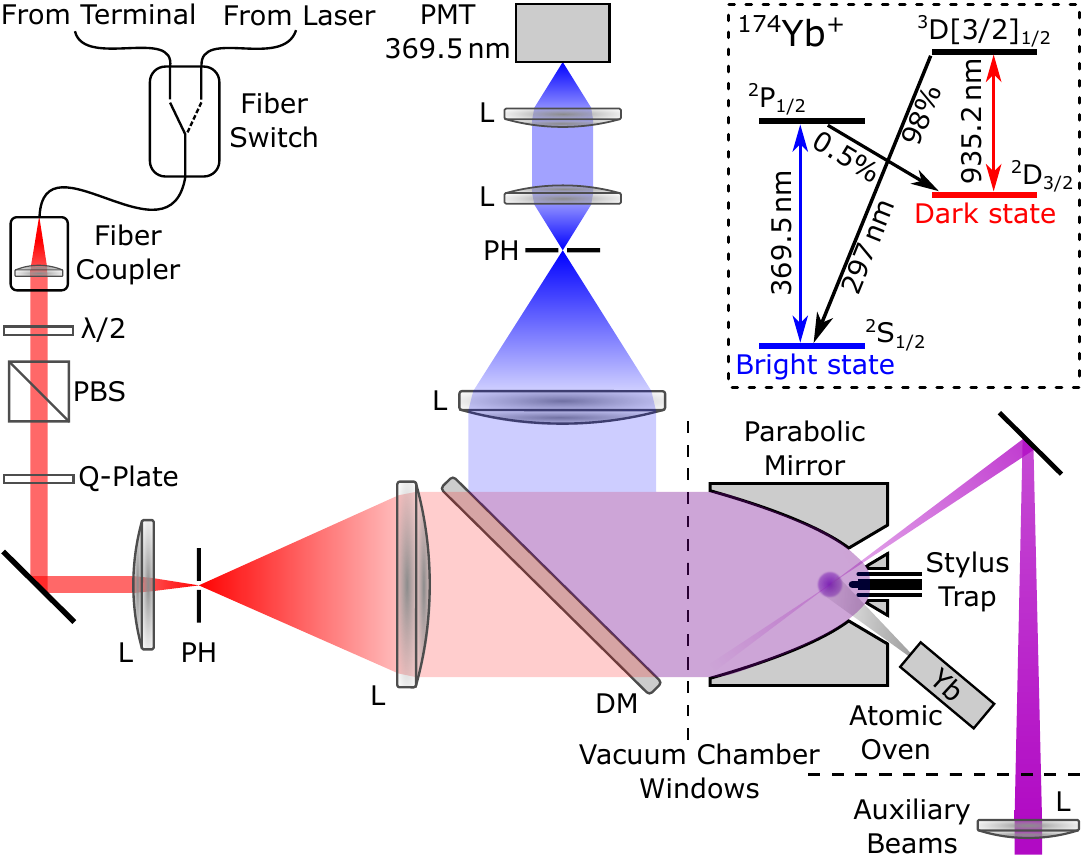}
    \caption{Schematic of the ion trap setup for coupling the photons from the atmospheric transmission channel to the ion. A single \({}^{174}\mathrm{Yb}^+\) ion is trapped in the focus of a deep parabolic mirror. Auxiliary laser beams are used to cool the ion and prepare it for the interaction with photons from the airborne source with a wavelength of 935\,nm. Light from the fiber output of the QuBUS ground station is first converted from a Gaussian mode to a doughnut-shaped mode using a q-plate. After reflection from the parabolic mirror, the resulting radially ingoing mode has a large overlap with the dipole pattern of the ion, thus facilitating efficient coupling. Fluorescence photons emitted by the ion at a wavelength of 369.5\,nm are collected by the parabolic mirror and directed into the detection setup, which includes a photomultiplier tube (PMT) with a spectral filter. Optical aberrations of the mirror are compensated using a phase correction plate (not shown). \textsf{L}: Lens, \textsf{DM}: Dichroic mirror, \textsf{PH}: Pinhole, \textsf{PBS}: Polarizing beam splitter. The inset shows the relevant energy levels of \({}^{174}\mathrm{Yb}^+\).}
    \label{fig:ion_trap_setup}
\end{figure}

In order to achieve a high coupling efficiency between the light field from the aircraft and the trapped ion, a setup similar to that described in Ref.~\cite{Fischer2014-cd} is used. This setup is capable of converting the output of a single-mode fiber to an ingoing spherical linear-dipole mode impinging on a single ion, which is trapped in the focus of a deep parabolic mirror. Figure~\ref{fig:ion_trap_setup} shows a schematic of the corresponding setup. A stylus-like trap \cite{10.1038_nphys1311} is used to generate the trapping potential for the single \({}^{174}\mathrm{Yb}^+\) ion (for trap and parabolic mirror parameters see Appendix~\ref{appendix:trap_parameters}). The geometry of the trap and the parabolic mirror, as well as the ion loading and Doppler cooling procedure, have previously been described in detail in \cite{maiwald2012collecting}.

To efficiently couple light with a wavelength of 935\,nm from the aircraft to the ion in the laboratory, the output of the polarization maintaining fiber from the QuBUS is first converted from a linearly polarized Gaussian mode to a radially polarized doughnut mode with a flat phase front and the amplitude distribution of a first-order Laguerre-Gaussian (\(\mathrm{LG}_{10}\)) mode (referred to as ``doughnut mode'' hereafter). A zero-order vortex half-wave retarder plate (q-plate) is used for this purpose together with a filter pinhole. The resulting doughnut beam is then transmitted through a dichroic mirror (DM) onto the parabolic mirror. This dichroic mirror transmits light with a wavelength of 935\,nm and is highly reflective at a wavelength of 369.5\,nm. A phase correction plate is placed in front of the parabolic mirror to compensate for the optical aberrations of the mirror. Upon reflection of the doughnut mode from the parabolic mirror, the doughnut mode is subsequently converted to a spherical mode which has a theoretical coupling strength of up to approximately \(90\,\%\) with a spherical linear-dipole mode \cite{golla2012generation}. This mode closely resembles the emission pattern of the linear dipole mode of the ion, thus facilitating efficient coupling as previously shown on other transitions~\cite{Fischer2014-cd, alber2017}.

The ion is Doppler cooled on the \(\mathrm{{}^{2}S_{1/2} \leftrightarrow {}^{2}P_{1/2}}\) dipole transition at a wavelength of 369.5\,nm with a narrowband laser. Light scattered by the ion is collected by the parabolic mirror~\cite{maiwald2012collecting} and reflected by the dichroic mirror into the detection setup. 

A telescope with a filter pinhole is used to suppress stray light originating from scattering of the laser beams on the trap electrodes close to the ion. After spectral filtering, the light is focused onto a photomultiplier tube (PMT), and the output pulses are recorded using an FPGA-based time tagging device.

\section{Methodology and Results}
\label{sec:methods}
\subsection{Flight Path Considerations}
In 2025, the measurement flights were conducted in two flight campaigns set in spring, ranging from late March to early April, and fall, ranging from late September to early October. 
On each flight day, the aircraft flew half-circles, centered around the QuBUS ground station, with a radius of 10\,km at an altitude of approximately 3\,km. To avoid cloud interference, the altitude was reduced to about 1.8\,km when necessary. Each overflight---consisting of a half-circle followed by a turnaround loop---lasted approximately 8 minutes, with an effective measurement time of up to 6 minutes. After each overflight the aircraft returned along the same path in the opposite direction. 
The flights took place between early afternoon and dusk and had an overall loitering time of maximally four hours in the vicinity of the MPL building in Erlangen. During this time, the flight path was chosen such that the half-circles reached from North to South and vice versa while extending in eastward direction. This orientation prevented the telescope from being pointed directly towards the sun, thus only collecting potential stray sunlight reflected from the aircraft fuselage. 


\subsection{Preparations for the Interaction}
\label{sec:methods_Interaction_Prep}
At the beginning of each flight, the onboard wavelength meter was calibrated before take-off to ensure that the wavelength of the light emitted from the aircraft was correct. The onboard 935\,nm laser was first tuned to the \(^{2}\mathrm{D}_{3/2} \leftrightarrow {}^{3}\mathrm{D}\!\left[3/2\right]_{1/2}\) transition of the ion based on the reading from the pre-calibrated wavemeter, before sending the light from the laser to the ground station. Another 935\,nm reference laser on the ground was precisely stabilized to the atomic transition. A heterodyne measurement was then performed between the two lasers. The frequency of the beat signal was communicated to the operator on board the aircraft, enabling the determination of the deviation between the onboard wavemeter reading and the atomic transition. After re-calibrating the wavemeter, the onboard 935\,nm laser was tuned to the updated frequency corresponding to the atomic transition and coupled into the WGMR in counter-propagating direction. The WGMR tuning parameters were then adjusted to assure that the 935\,nm laser was resonant with the cavity mode of the signal wavelength. This guarantees that the wavelength of the signal was at the desired value.

In preparation for the coupling of light originating from the aircraft to the single trapped ion on the ground, the ion has to be positioned in the focus of the parabolic mirror to achieve efficient coupling. For this purpose, a fiber switch is used in the ion receiver setup to switch between the fiber output from the QuBUS and the output from the reference laser on the ground. This ensures that the light collected by the QuBUS travels along the same beam path as the reference laser, which is now used here for alignment purposes only. The ion is positioned in the focus of the mirror by moving the ion trap assembly with a piezo stage on which it is mounted and maximizing the rate of photons scattered by the ion. After the alignment process, the fiber switch is set to transmit light collected by the QuBUS through the setup to the ion again.

\subsection{State-Sensitive Measurement Procedure}
The following method is used in order to distinguish the different electronic states of the ion. The energy level structure of the \({}^{174}\mathrm{Yb}^+\) ion allows for discrimination between the different electronic states in which the ion can be found. The level structure exhibits a dipole transition between the \(\mathrm{{}^{2}S_{1/2}}\) ground state and the \(\mathrm{{}^{2}P_{1/2}}\) excited state at a wavelength of 369.5\,nm. From the \(\mathrm{{}^{2}P_{1/2}}\) state, the ion can decay into the metastable \(\mathrm{{}^{2}D_{3/2}}\) state. To detect the coupling of light from the aircraft to the ion, we prepare the ion in the metastable \(\mathrm{{}^{2}D_{3/2}}\) state from which the ion can be repumped to the \(\mathrm{{}^{2}S_{1/2}}\) state by absorbing light (from the aircraft) at a wavelength of 935\,nm. It is therefore of importance to be able to differentiate between the ground state and the metastable state of the ion. 

In order to distinguish whether the ion is in the \(\mathrm{{}^{2}S_{1/2}}\) ``bright'' state or in the metastable \(\mathrm{{}^{2}D_{3/2}}\) ``dark'' state, we make use of the fact that, depending on the internal electronic state of the ion, it scatters different amounts of photons at a wavelength of 369.5\,nm. By measuring the corresponding histograms of the number of detected photons, when the ion is prepared in the one or the other state, one can decide upon a threshold number of ``click'' events to distinguish between these two states. See Appendix \ref{appendix:state_detection} for details.

The measurement procedure to detect successful coupling of light from the aircraft to the ion is then as follows. First, the ion is Doppler cooled using auxiliary laser beams for a duration of \(50\,\)\textmu s. Next, the ion is prepared in the ``dark'' \(\mathrm{{}^{2}D_{3/2}}\) metastable state for a duration of \(100\,\)\textmu s after which it is susceptible to photons at 935\,nm. Finally, during the interaction time window of \(200\,\)\textmu s, a laser with a wavelength of 369.5\,nm, which is close to the resonance of the \(\mathrm{{}^{2}S_{1/2} \leftrightarrow {}^{2}P_{1/2}}\) dipole transition, is used to read out the state of the ion. If photons with a wavelength of 935\,nm collected from the aircraft are successfully coupled to the ion during the interaction time window, the ion is subsequently repumped out of the metastable state into the ``bright'' \(\mathrm{{}^{2}S_{1/2}}\) ground state with high probability. In this case, the ion then scatters photons with a wavelength of 369.5\,nm on the dipole transition, which can be detected by the PMT in the detection setup. However, if no photons with a wavelength of 935\,nm are coupled to the ion, the ion remains in the ``dark'' metastable state and thus no photons are scattered on the dipole transition, such that only stray light and detector dark counts are detected. 
This measurement cycle is repeated approximately 1.2 million times throughout the six-minute duration which the aircraft takes to complete each half-circle overflight. Background measurements were taken during the turning loop at the end of each overflight to investigate the influence of sunlight and other light sources on the measurement results, as well as the occasional spontaneous decay from the \(\mathrm{{}^{2}D_{3/2}}\) state to the \(\mathrm{{}^{2}S_{1/2}}\) state.

\subsection{Coupling of Light from the Aircraft to the Ion}
\label{sec:coupling_light_airplane_ion}
\begin{figure}
    \centering
    \includegraphics[width=.95\columnwidth]{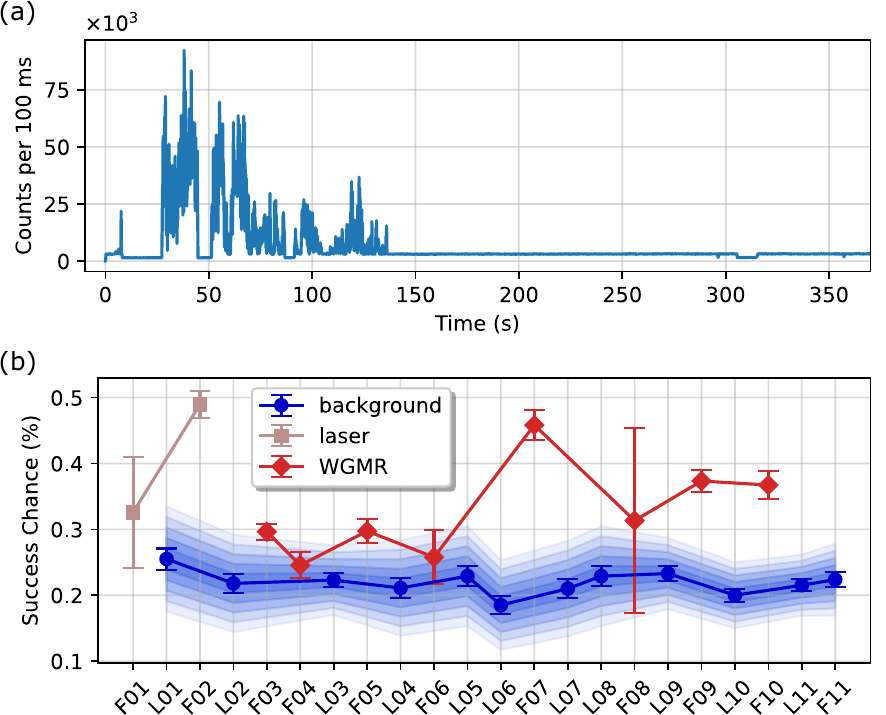}
    \caption{(a) Count rate of detected photons emitted by the ion at a wavelength of 369.5\,nm during an overflight upon being repumped out of the ``dark'' \(\mathrm{{}^{2}D_{3/2}}\) metastable state by 
    laser light from the aircraft. 
    Strong fluctuations in the count rate illustrate the instability of the link due to various reasons. After approximately 140\,s the optical link was lost and could not be reestablished for the remainder of the overflight. (b) Measured success chance to repump the ion during overflights (\textsf{F}) with attenuated light from a laser (brown 
    points), as well as light from the WGMR (red 
    points). Background measurements were conducted during turning loops (\textsf{L}) in between overflights (blue 
    points, except ``\textsf{F}\texttt{11}'' which was measured during an overflight). 
    Blue bands indicate the uncertainty of the measured success chance, with each band corresponding to a multiple of the standard deviation.}
    \label{fig:result_trace_success_chance}
\end{figure}

As a first proof of concept, light from a bright laser onboard the aircraft with a wavelength of 935\,nm and an output power of 30\,mW was transmitted through the free-space channel to the QuBUS ground station The successful coupling of bright laser light to the ion can be directly observed in the measured count rate of the detector, shown in Fig.~\ref{fig:result_trace_success_chance}(a). High count rates are observed whenever a link between the aircraft and the QuBUS is established. The strong fluctuations in the count rate illustrate the instability of the link due to atmospheric disturbances and cloud coverage, leading to tracking instability between the aircraft and the QuBUS, among others. The instability of the link was partially mitigated by conditioning the measurement cycles on the successful detection of a co-propagating bright laser beam with a wavelength of \SI{1550.12}{\nm}. Only measurement time frames in which the power of this laser exceeded a threshold were considered as valid.

As a next step, the output power of the laser onboard the aircraft with a wavelength of 935\,nm was attenuated to approximately \(300\)\,nW, which roughly corresponds to the maximum output power of the signal beam generated by the WGMR when operated in the OPO regime. The interaction success chance was then calculated for each overflight or turning loop by dividing the number of measurement cycles in which successful repumping of the ion occurred by the total number of valid measurement cycles. Upon detection of the co-propagating laser light, the time window for valid measurement cycles was opened for a duration of 100\,ms during which light may be coupled to the ion. All measurement cycles were considered valid for background measurements since no link was established during the turning loop of the aircraft.

To verify that the co-propagating laser light at a wavelength of \SI{1550.12}{\nm}, as well as light from other experiments running in parallel to our experiment, did not influence our measurement results, the laser with a wavelength of 935\,nm and the WGMR onboard the aircraft were switched off during the last overflight while all other experiments were still running. This background measurement is labeled ``F11'' in Fig.~\ref{fig:result_trace_success_chance}(b) and shows no significant deviation from other background measurements taken during the turning loops. The non-zero success chance measured for the background is explained in Appendix \ref{appendix:state_detection}.

A significant increase in the interaction success chance compared to the background was measured with the attenuated laser beam [brown data points in Fig.~\ref{fig:result_trace_success_chance}(b)]. This confirms that the ion receiver setup is capable of coupling even low amounts of light to the ion and subsequently detecting an increase in the number of successful interactions. Due to link instabilities during some overflights, the number of valid measurement cycles and thus also the number of cycles with successful repumping of the ion were low, resulting in large uncertainties in the measured success chance (see Appendixes \ref{appendix:link_stability_meas} and \ref{appendix:link_stability_influence} for details).

After the successful coupling of attenuated laser light to the ion, the onboard 935\,nm laser was turned off and light with a wavelength of 935\,nm from the WGMR, operated in the OPO regime with an output power of approximately 100\,nW, was instead sent through the free-space channel to the QuBUS ground station. After channel losses of \(55.0\pm4.2\,\mathrm{dB}\) (see Appendix \ref{appendix:link_stability_meas}), this corresponds to approximately 0.06 photons per lifetime of the \(^{3}\mathrm{D}\!\left[3/2\right]_{1/2}\) state exiting the fiber output in the ion lab. An increase in the interaction success chance was measured for multiple overflights (red data points in Fig.~\ref{fig:result_trace_success_chance}(b)). On the one hand, this shows that the WGMR can be operated onboard the aircraft and produce light that can reliably address the atomic transition, despite the accompanying challenges such as mechanical vibrations and temperature fluctuations inside the cabin. On the other hand, this shows that the ion receiver setup is capable of verifying the coupling of light to a single ion despite the high losses.

\section{Conclusion}
We have demonstrated successful coupling of light from a laser and a WGMR based source onboard an aircraft to a single ion trapped in the focus of a deep parabolic mirror on the ground. 

Challenges were encountered in the link between the aircraft and the QuBUS due to atmospheric disturbances and cloud coverage leading to tracking instabilities. Nevertheless, we successfully coupled light from the aircraft to the ion during time periods in which a link was established.

We have furthermore demonstrated that the WGMR setup is resilient against mechanical vibrations and temperature fluctuations present inside the cabin of an unpressurized aircraft. The wavelength of the output light from the WGMR was tuned to the atomic transition via heterodyne beat measurements between a laser onboard the aircraft and a reference laser on the ground.

\section*{Acknowledgments}
This research was conducted within the scope of the project QuNET, funded by the German Federal Ministry of Research, Technology, and Space (BMFTR) in the context of the federal government’s research framework in IT-security ``Digital. Secure. Sovereign'', and by European Union’s Horizon Europe research and innovation programme under the project “Quantum Secure Networks Partnership". The authors gratefully acknowledge the support of the DLR Flight Operations department in Oberpfaffenhofen during the experimental campaign.\\
\\
Th.D., M.F., M.S., and C.M. designed and planned the experiment. S.H., and Th.D. developed the WGMR source and analyzed the source related data. S.H. operated the WGMR source on the aircraft. Th.D, C.R., and F.M. coordinated the flight certification process of the WGMR source. H.D., S.L., and M.F. operated the ion trap setup and analyzed the coupling related data. M.R., P.K., C.W., I.G., Y.H., M.L., and M.G. set up and operated the QuBUS aircraft tracking system and the AO system. T.P., L.B., N.S., and G.S. developed and operated the polarization de-rotation setup. C.R. and T.D. operated the FELT2 during flights and planned the flight schedules. S.H., H.D., S.L., M.F., and Th.D. wrote the initial draft of the manuscript. M.S., F.S., C.M., G.L., F.M., and M.L. supervised the project. All authors contributed in writing this manuscript.

\appendix

\section{WGMR FREQUENCY TUNING}
\label{appendix:wgmr_freq_tuning}
The WGMR used in this experiment is made from z-cut lithium niobate doped with 5\,\% MgO. It has a major radius of \( R \approx \SI{0.75}{\mm} \) and a minor radius of \(r \approx \SI{0.13}{\mm}\). The temperature of the WGMR is actively stabilized at approximately \SI{25}{\celsius} to achieve type-I phase matching with the signal close to target frequency. Fine tuning of the frequency is realized by applying mechanical stress on the WGMR~\cite{PhysRevLett.103.053901}. More specifically, an aluminum rod mounted on a vertical nanopositioner is placed on top of the WGMR. By applying a voltage to the nanopositioner, the rod pushes against the WGMR and thus deforms it, resulting in a shift of its resonance frequency~\cite{huang2026}. 


\section{WGMR FREQUENCY STABILITY}
\label{appendix:wgmr_freq_stability}
\begin{figure}[hbpt!]
    \centering
    \includegraphics[width=.95\columnwidth]{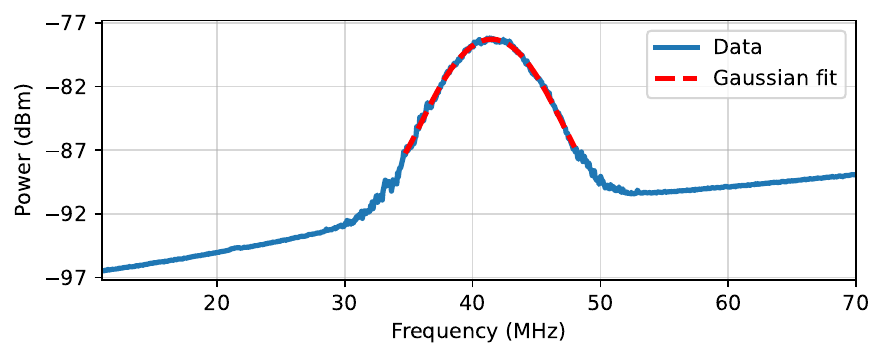}
    \caption{Heterodyne beat signal between the OPO signal beam from the WGMR and the stabilized reference laser. The trace shows an average over 2925 individual spectra acquired over a 10-minute duration with an acquisition time of approximately \SI{207}{\milli\second} per spectrum.}
    \label{fig:WGMR_OPOspectrum}
\end{figure}

The frequency instability of the signal beam generated by the WGMR in the OPO regime is characterized by performing heterodyne measurements. For this purpose, the signal beam is beat with a reference laser with a linewidth of less than \SI{10}{\hertz}, which is frequency-stabilized to a frequency comb. The beat signal is recorded using an electrical spectrum analyzer. Measurements are taken over a ten-minute duration with an acquisition time of approximately \SI{207}{\milli\second} per spectrum. The averaged spectrum over all measurements is shown in Fig.~\ref{fig:WGMR_OPOspectrum}. By fitting a Gaussian function to the averaged spectrum, we determined the full width at half maximum to be \(6.88\pm0.06\)\,MHz. Given that the bandwidth of the reference laser is several orders of magnitude narrower than the measured beat signal, the measured frequency instability of the beat signal is mainly caused by the frequency instability of the OPO signal beam.

\begin{figure}[hbpt!]
    \centering
    \includegraphics[width=.95\columnwidth]{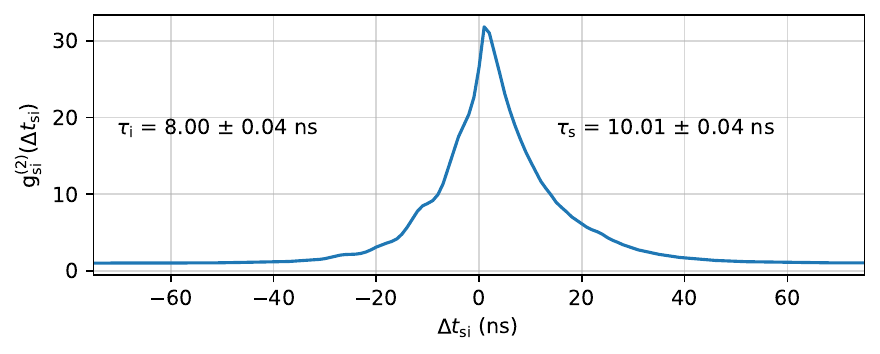}
    \caption{Normalized second-order correlation function between signal and idler. The decay time constants are \(8.00 \pm 0.04\)\,ns for the idler, and \(10.01 \pm 0.04\)\,ns for the signal. The difference in the time constants is due to the different wavelength of signal and idler.}
    \label{fig:g2}
\end{figure}

We also show that the WGMR can be used as a heralded single photon source. A Glauber correlation function between the signal and idler is shown in Fig.~\ref{fig:g2}. The pump power during this measurement is about \SI{300}{nW}, and the coupling efficiency is about \(60\,\%\). Based on the decay time constants, we determine the bandwidth of the signal to be \(2\pi \cdot \SI[separate-uncertainty = true]{15.90\pm0.02}{\mega\hertz}\) and that of the idler to be \(2\pi \cdot \SI[separate-uncertainty = true]{19.89\pm0.10}{\mega\hertz}\). The spectral brightness of the signal is \SI{1.57}{\per\second\per\milli\watt\per\mega\hertz}. The bandwidth difference between OPO and spontaneous parametric down conversion regimes results from the distance between the out-coupling prism and the WGMR~\cite{huang2024polarization}.

\section{WGMR ONBOARD PERFORMANCE}
\label{appendix:wgmr_performance}
\begin{figure}[hbpt!]
    \centering
    \includegraphics[width=.95\columnwidth]{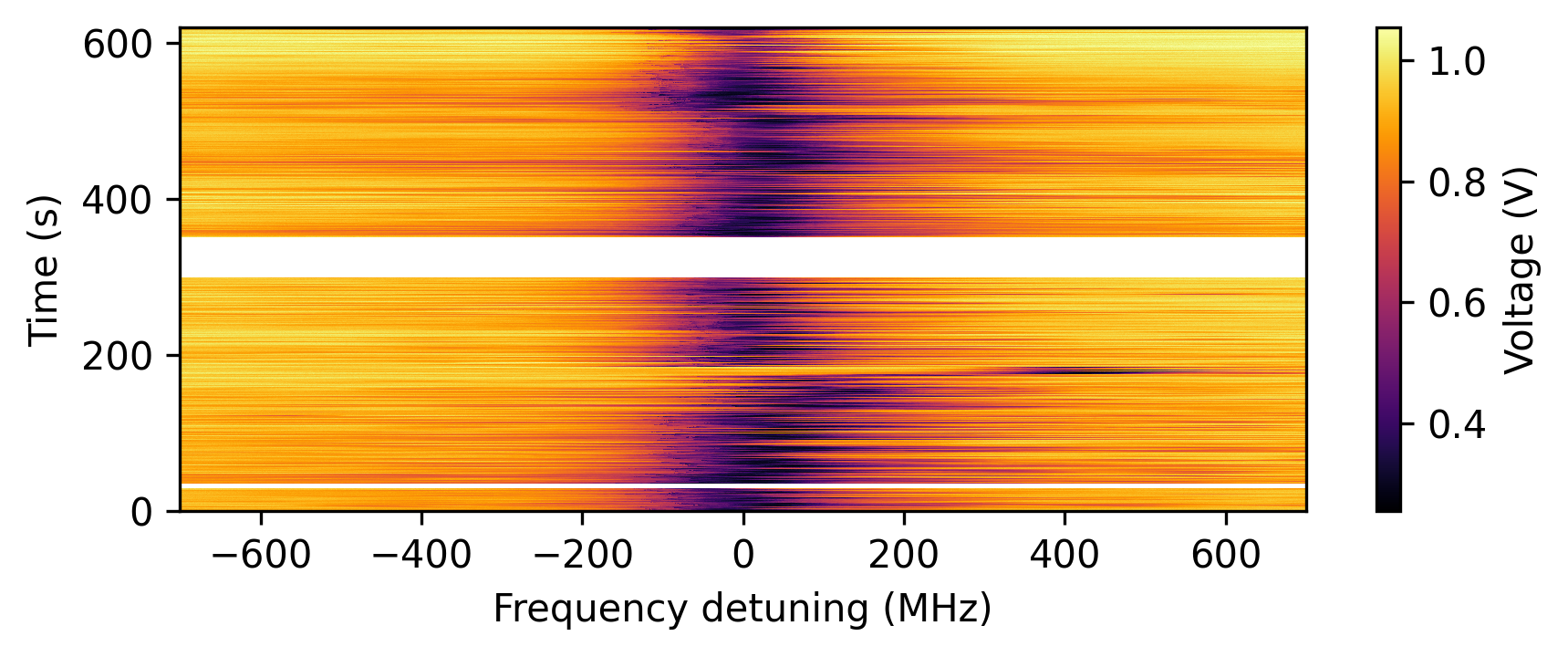}
    \caption{Reflected pump spectra recorded onboard the aircraft during an overflight. The total measurement duration is approximately ten minutes, and the time interval is \SI{300}{ms}. White areas shown in the plot indicate data missing due to technical issues.}
    \label{fig:WGMR_onboard}
\end{figure}

During one of the overflights, the reflected pump spectrum was continuously recorded in \SI{300}{\milli\second} intervals. The result is shown in Fig.~\ref{fig:WGMR_onboard}. For each trace, the resonance frequency is extracted to characterize the stability of the WGMR. The standard deviation of the resonance frequency across all measured spectra is about \SI{69}{MHz}. The drift observed at approximately \SI{190}{s} was attributed to changes in ambient temperature. As the optical setup is housed within a custom aluminum enclosure alongside several electronic devices, heat accumulates during operation, thus compromising the thermal stability of the WGMR. In most cases, this can be compensated for by using the 445\,nm laser used for WGMR temperature stabilization. However, above a certain threshold, the laser can no longer compensate for the heat accumulation, resulting in loss of the mode lock. This issue can be resolved by resetting the setpoint of the temperature controller used in the experiment. The white areas shown in Fig.\ref{fig:WGMR_onboard} are due to a software failure that caused data to be lost during those time periods.

\section{ION TRAP}
\subsection{Trap Setup}
\label{appendix:trap_parameters}
The ion trap used in the experiment is similar to that reported in Ref.~\cite{alber2017}. A new combination of parabolic mirror and trap electrodes was implemented leading to a Strehl ratio estimate of 81\% at the wavelength of 935\,nm deduced from interferometric measurements~\cite{leuchs2008}. The trap was driven at an RF frequency of \(2\pi \cdot\ 5.1\)\,MHz in order to create the trapping potential, resulting in trap frequencies of \(2\pi \cdot 450\)\,kHz and \(2\pi \cdot 455\)\,kHz for the two radial directions and \(2\pi \cdot 900\)\,kHz for the axial direction.

\subsection{Ion State Detection}
\label{appendix:state_detection}
\begin{figure}[hbpt!]
    \centering
    \includegraphics[width=.95\columnwidth]{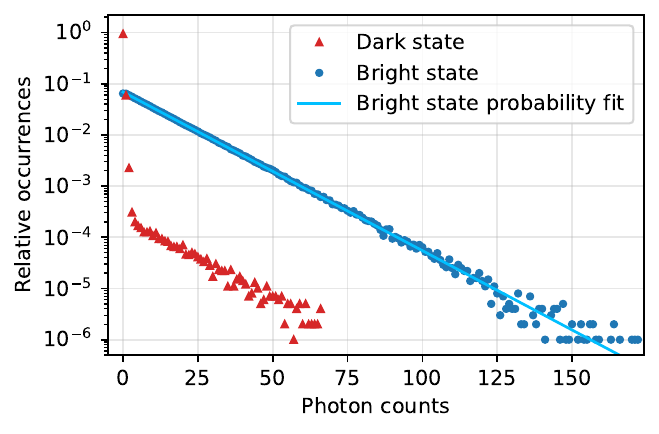}
    \caption{Relative occurrences of detected photon counts when the ion is either prepared in the \(^2\mathrm{S}_{1/2}\) ground state (``bright'' state, shown in blue) or in the \(^2\mathrm{D}_{3/2}\) metastable state (``dark'' state, shown in red). Equation \ref{eq:probability_detection}, which describes the distribution of photon counts for the bright state measurement, was fitted to the corresponding data points.}
    \label{fig:state_discrimination}
\end{figure}

Histograms of scattered 369.5\,nm photons are recorded in order to determine the threshold for the number of detection events used to distinguish between the ion being in the ``dark'' \(\mathrm{{}^{2}D_{3/2}}\) metastable state and the ``bright'' \(\mathrm{{}^{2}S_{1/2}}\) ground state (see Fig.~\ref{fig:ion_trap_setup}). For this purpose, the probability of detecting a certain number of 369.5\,nm photons emitted by the ion before it decays into the metastable state is first derived, as well as the resulting photon number distribution when detection losses are also taken into account. This method utilizes the branching ratio of \(\beta = 0.995\) for the ion to decay from the \(\mathrm{{}^{2}P_{1/2}}\) excited state back to the \(\mathrm{{}^{2}S_{1/2}}\) ground state after initial excitation \cite{PhysRevA.76.052314}. The theoretical consideration to determine the relative probabilities of the detection setup is as follows: The ion is initially prepared in the \(\mathrm{{}^{2}S_{1/2}}\) ground state. Laser light with a wavelength of 369.5\,nm is then used to excite the ion via the \(\mathrm{{}^{2}S_{1/2} \leftrightarrow {}^{2}P_{1/2}}\) dipole transition to the excited state. Subsequently, the ion can either decay back to the ground state with the branching ratio \(\beta\) by spontaneously emitting a photon at a wavelength of 369.5\,nm, or it can decay to the \(\mathrm{{}^{2}D_{3/2}}\) metastable state with a probability of \(1 - \beta\). If the ion decays back to the ground state, it can be subsequently excited by the laser light to the excited state again, thus repeating the cycle and possibly spontaneously emitting more photons in the process. However, if the ion decays to the metastable state, no further photons can be emitted on the 369.5\,nm transition since the population is effectively trapped in the comparatively long lived state. The probability of the ion to emit \(n\) photons is thus given by \(P_\mathrm{scat}(n) = \beta^n\,(1 - \beta)\). However, due to losses in the detection setup, the probability of actually detecting \(k\) photons is given by

\begin{equation}
\begin{split}
    P_\mathrm{det}(k) &= \sum_{n=k}^{\infty}\, 
    \begin{pmatrix}
        n \\ k
    \end{pmatrix}
     \, \eta^k \, (1-\eta)^{n-k} \, P_{\mathrm{scat}}(n)\\
    &= \frac{(1-\beta) \, \beta^k \, \eta^k}{(1+\beta\,(\eta -1))^{(k+1)}}\,,
\end{split}
\label{eq:probability_detection}
\end{equation}

where \(\eta\) is the overall detection efficiency. To obtain the distribution of detecting \(k\) photons in the experiment, the ion is repeatedly prepared in the ground state and then continuously excited with a laser on the dipole transition. The number of photons detected in each repetition is recorded and accumulated in a histogram (blue data points in Fig.~\ref{fig:state_discrimination}). The resulting distribution is well modeled by Eq.\ref{eq:probability_detection}. By fitting Eq.\ref{eq:probability_detection} to the experimental data, we extract the overall detection efficiency of our setup as \(\eta = 6.795 \pm 0.004\,\%\).

In order to determine the detection threshold for signaling the absorption of a photon at 935\,nm, the background noise level caused by the remaining stray light in our setup is also measured. For this purpose, the previous measurement was repeated with the ion now initially being prepared in the metastable ``dark'' state. Illuminating the ion with laser light, resonant with the 369.5\,nm transition, therefore does not cause the ion to scatter photons. Hence, the remaining detection events predominantly stem from laser stray light as well as detector dark counts, which follow a Poissonian distribution.
This background measurement, therefore allows us to choose a threshold for the number of detection events to distinguish between the ion being in the ``dark'' \(\mathrm{{}^{2}D_{3/2}}\) metastable state and the ``bright'' \(\mathrm{{}^{2}S_{1/2}}\) ground state. The corresponding histogram is shown in red in Fig.~\ref{fig:state_discrimination}. The natural decay of the ion from the metastable state to the ground state during the measurement time window leads to a tail in the histogram towards higher photon counts, following the same distribution as the ``bright'' state. However, the relative occurrence of the tail lies more than two orders of magnitude below the ``bright'' state measurement and is therefore neglected.

Based on this principle, the measurement data gathered during the interaction experiment was evaluated for different threshold values to optimize the signal-to-noise ratio of the resulting success chance. This is performed for data from each flight day in order to mitigate varying amounts of stray light from the environment and changes in detection efficiency due to alignment. For the data shown in Fig.~\ref{fig:result_trace_success_chance}(b), the optimal threshold for a successful interaction was found to be nine or more detection events, given the detection efficiency stated above and a mean Poissonian background of \(2.059\pm0.005 \) detected photons per interaction time window.

\section{LINK STABILITY}
\subsection{Link Stability Measurements}
\label{appendix:link_stability_meas}
\begin{figure}[hbpt!]
    \centering
    \includegraphics[width=.95\columnwidth]{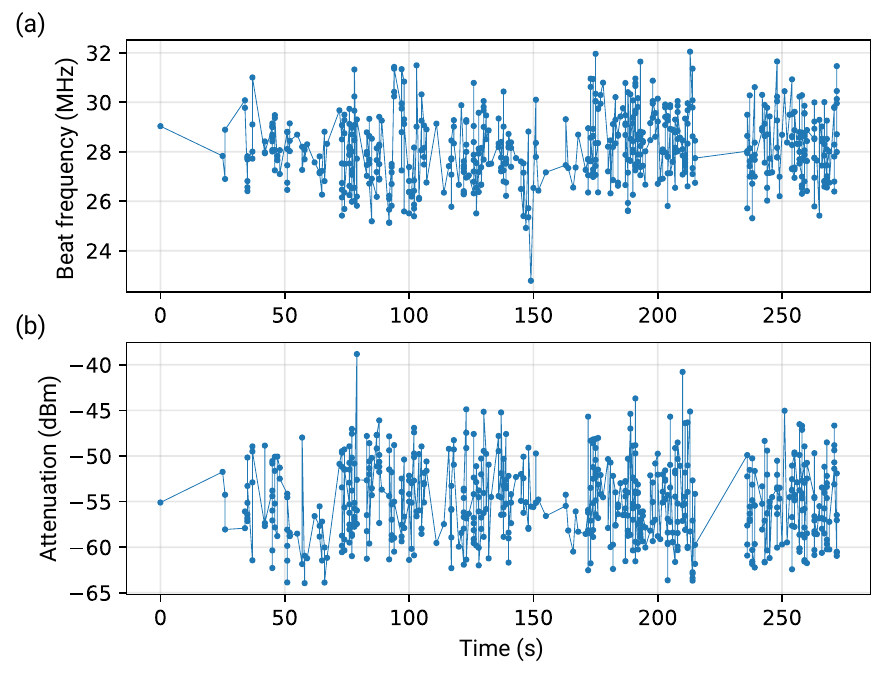}
    \caption{(a) Beat frequency between the laser beam from the aircraft and the stabilized reference laser on ground during one overflight. (b) Attenuation measured during the same overflight as shown in (a).}
    \label{beat_signal_freq_attenuation}
\end{figure}

To characterize the link stability with respect to frequency and attenuation, a heterodyne beat signal measurement was performed between the laser beam from the aircraft and the reference laser on the ground which was frequency stabilized to the ion’s \(^{2}\mathrm{D}_{3/2} \leftrightarrow {}^{3}\mathrm{D}\!\left[3/2\right]_{1/2}\) transition. Figure~\ref{beat_signal_freq_attenuation}(a) shows the frequency stability and Fig.~\ref{beat_signal_freq_attenuation}(b) the link attenuation. The airborne laser was detuned approximately 28\,MHz relative to the reference laser for the heterodyne measurement. The frequency fluctuations due to the link were measured to have a standard deviation of 1.37\,MHz. These heterodyne measurements were performed with the Doppler shift compensation disabled. Since the linewidth of the targeted transition is smaller than the observed frequency fluctuations, the Doppler shift compensation was removed to avoid the associated losses of approximately 5\;dB. The total link loss between the aircraft and the heterodyne detection setup was measured to be \(55.0\pm4.2\,\mathrm{dB}\). Gaps in the recorded beat signal correspond to a temporary loss of the optical link between the aircraft and the ground station.

\subsection{Influence on interaction measurements}
\label{appendix:link_stability_influence}
\begin{figure}[H]
    \centering
    \includegraphics[width=.95\columnwidth]{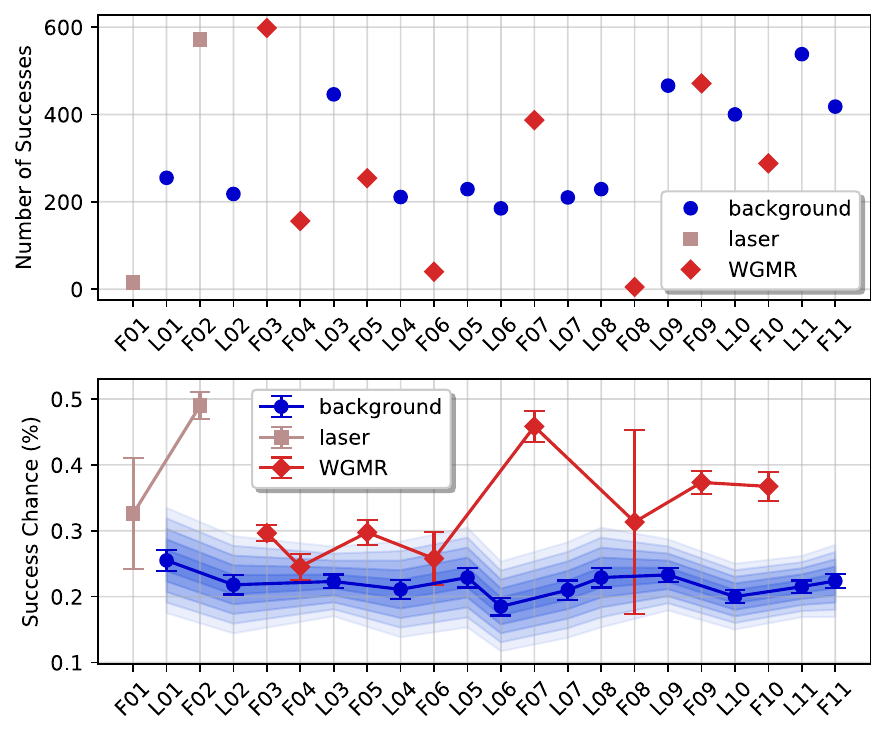}
    \caption{
    Successful measurement cycles and corresponding success chance during overflights (\textsf{F}) and turning loops (\textsf{L}). Attenuated 935 nm laser light (brown points), matched to the WGMR’s output power, and light from the WGMR (red points), were coupled to the single ion. A higher success chance was observed during overflights compared to background levels (blue points, except “\textsf{F}\texttt{11}”). The background “\textsf{F}\texttt{11}” was measured during an overflight with our experiment’s equipment switched off, to assess interference from parallel experiments. Blue bands show uncertainty, each corresponding to a multiple of the standard deviation.}    
    \label{fig:result_success_chance_laser_wgmr}
\end{figure}

Throughout an overflight, the ion was repeatedly laser-cooled and prepared in the \(^2\mathrm{D}_{3/2}\) metastable state for interaction with light from the aircraft. However, due to link instabilities from atmospheric disturbances, a stable link was established only during a fraction of measurement cycles. A co-propagating \SI{1550.12}{nm} laser beam was used to identify valid link periods; upon detection, a 100 ms window was opened for valid measurements. This enables a more accurate determination of the interaction success chance (Sec.~\ref{sec:coupling_light_airplane_ion}) by filtering out linkless cycles. However, instabilities shorter than 100~ms cannot be resolved, so some windows may still contain invalid cycles. Consequently, the calculated success chance tends to underestimate the true value. The filtering also causes fluctuating numbers of valid and successful cycles across overflights, leading to variable uncertainties—especially during highly unstable links. The absolute number of successes and success chance for multiple overflights are shown in Fig.\ref{fig:result_success_chance_laser_wgmr} for both laser and WGMR sources. Background measurements were taken during turning loops, where no stable link could be maintained due to aircraft orientation. Here, all cycles were considered valid and used to determine the background success chance from sunlight and other sources. The number of cycles varied between background measurements due to differences in turn duration and the experiment’s dynamic nature.

\bibliography{bibliography}

\end{document}